# From student-AI interaction to final artefact: Attributing methodological responsibility in a GenAI-supported postgraduate assignment

**Simon Rudkin[1,*] and Panos Sousounis[1]**

**[1] School of Social Sciences, University of Manchester, UK**

## Abstract

Generative AI can contribute directly to the methodological choices through which students turn a research task into a final disciplinary artefact. Assessing such work therefore requires evidence about how students select data, evaluate methods, challenge suggestions and retain responsibility for consequential decisions. We examine matched student-AI interaction records and final reports from a postgraduate Data Science assignment to ask what can be learned when evidence from the research process is connected to the submitted product. Strong uptake of methodological reasoning can coexist with delegation of report-ready production, so neither a polished report nor a sophisticated AI exchange is sufficient evidence of responsibility on its own. We develop methodological responsibility as a decision-specific lens for attributing choices that connect data, analytical operations and substantive claims. Matching selected evidence from the research process to final artefacts can strengthen or qualify that attribution by showing whether expressed criteria, challenge and verification are enacted in the work submitted. Assessment should therefore elicit compact evidence around consequential decisions rather than reward transcript volume.

*** Corresponding Author. Address for Correspondence: G24 Humanities Bridgeford Street, University of Manchester, Oxford Road, Manchester, M13 9PL, United Kingdom. Email:** simon.rudkin@manchester.ac.uk

## 1. Introduction

Higher-education assessment relies on observable performances and artefacts from which claims about student capability are inferred (Fawns et al., 2026; Weidlich, 2026). Generative Artificial Intelligence (GenAI) weakens some familiar product-based inferences because fluent text, code and analysis can be produced without the final artefact showing whether the student exercised the targeted understanding or judgement (Ebrahimzadeh et al., 2026; Weidlich, 2026). Product and process evidence therefore remain proxies for capability rather than direct access to it (Fawns et al., 2026). Assessed process records can add evidence about production, but they can also be selective, curated and shaped by task incentives (Winstone et al., 2026; Mohamed & Temimi, 2026). An important further distinction is made between GenAI and the broader family of AI tools. Henceforth, AI is used as a collective term of which GenAI is a specific subset. GenAI is distinct from Agentic AI in that the former is producing responses based upon specific human conversation inputs, where the latter involves AI agents talking with each other absent of a human conversation. Because agentic AI does not provide an assessable role for the student, what follows is focused entirely on GenAI. The resulting problem is evidential: what can an assessor reasonably attribute to the student when GenAI participates in disciplinary work?

Student-AI interaction varies from instruction-driven requests to refinement, critique and integration (Saqr et al., 2026; Isaza Dominguez et al., 2026). Students also differ in AI confidence, access and literacy (Beckman et al., 2025). A binary measure of GenAI use therefore obscures whether students set criteria, compare alternatives, challenge outputs, verify claims or delegate production (Oliveira et al., 2025; Du &

Yuan, 2026). Logged exchanges preserve observable activity during GenAI-supported work, but those traces should not be treated as direct measures of learning or cognition (Isaza Dominguez et al., 2026; Chang & Li, 2026).

Process-oriented assessment makes selected stages of production available for judgement through drafts, revisions, reflections, verification and other process windows (Winstone et al., 2026; Tsiligkiris, 2026). Yet process evidence is also partial and can become performative or retrospectively curated when students know it is assessed (Fawns et al., 2026; Mohamed & Temimi, 2026). GenAI therefore exposes two linked limits: a final artefact may not support confident attribution of production, while a process record cannot authenticate responsibility simply by existing (Ebrahimzadeh et al., 2026; Tsiligkiris, 2026).

Throughout the paper, process refers to the documented pathway from receiving the assignment task to producing the final report. The pathway includes problem framing, data and method selection, technical implementation, challenge and verification, interpretation, and decisions about what enters the submitted report. A process record is the assessed artefact through which part of that pathway becomes observable; it is not assumed to capture the complete production process or a student's internal cognition. We use process in this bounded sense throughout.

Existing studies connect student-AI interaction to writing outcomes, task performance and process-focused assessment (Cheng et al., 2024; Oliveira et al., 2025; Isaza Dominguez et al., 2026). A narrower question remains for research-style assessment: what does evidence from the research process add when the methodological decision it records can be located in the final disciplinary artefact? We examine the complete set of 43 submitted individual reports from a postgraduate module in Data Science taught in the School of Social Sciences at the University of Manchester. 41 reports could be aligned as verified GenAI interactions for the formal interaction audit[1]. Matched cases show that strong process-to-report uptake can coexist with delegation risk, so sophisticated interaction and strong final uptake do not by themselves settle who should be credited with each consequential decision. The paper's contribution is therefore decision-specific: matching evidence from the research process to the final product changes what can be attributed to the student.

Methodological responsibility names that attribution problem, not a new psychological capability. Evaluative judgement concerns decisions about quality (Tai et al., 2018; Bearman et al., 2024), epistemic responsibility concerns learner judgement and dependence across knowledge-related activity (Du & Yuan, 2026), and coauthorship integrity concerns accountability for AI-assisted work (Ebrahimzadeh et al., 2026). Our narrower object is the consequential choice linking data, analytical operations and substantive claims: who selected a proxy, accepted or rejected preprocessing, chose a comparator, checked an assumption or bounded an inference.

The study addresses two research questions:

- **RQ1.** Which interaction practices are present or prominent in the verified GenAI records, and where do attribution-relevant practices co-occur with delegative production?
- **RQ2.** How does methodological reasoning visible in process records relate to the final reports through process-to-report uptake and delegation risk?

RQ1 provides descriptive mapping of the submitted interaction corpus; RQ2 and the matched cases provide the primary decision-level evidence.

---

[1] The difference between the 43 submitted reports and the 41 verified GenAI interaction records reflects retrospective corpus alignment and verification rather than non-completion of the assessed process component. All 43 students received a mark for that component. The two cases excluded from the 41-case GenAI audit were retained in the broader evidence base and are explained in Section 3.2.

# 2. Student-AI interaction, process evidence and methodological responsibility

## 2.1. Student-AI interaction as observable educational process

Student-AI interaction can remain instruction-driven even across long exchanges, while richer engagement involves refinement, critique and strategic integration rather than prompt volume alone (Saqr et al., 2026; Isaza Dominguez et al., 2026). Prompt depth, response reliance, refinement and AI-supported problem solving also capture different behavioural features (Isaza Dominguez et al., 2026). Behavioural records therefore preserve distinctions that self-reported use or final products can compress, but they remain indicators of task behaviour rather than direct measures of learning.

Chang and Li (2026) take a stronger measurement position by treating prompts as observable externalisations of in-progress cognitive engagement and validating a fixed LLM classification pipeline. We adopt a narrower interpretation because the records here were assessed, potentially curated and tied to one disciplinary task. Prompts are treated as observable traces of expressed activity, and their evidential value depends on the task context and, for the central claim, on whether a corresponding methodological consequence appears in the final artefact (Fawns et al., 2026; Mohamed & Temimi, 2026).

An AI-supported action acquires meaning from the capability the assessment is intended to elicit (Weidlich, 2026). Extensive support can coexist with retained judgement when students verify and justify consequential choices, while brief use can displace judgement if an AI response settles the decision (Du & Yuan, 2026; Ebrahimzadeh et al., 2026). This distinction is especially important in research tasks, where measurement, preprocessing, comparison and interpretation shape the substantive claim rather than merely the efficiency of implementation (Davidson & Karell, 2025). Prompt length, conversation volume and technical fluency are therefore incomplete signals of methodological responsibility (Saqr et al., 2026; Isaza Dominguez et al., 2026).

## 2.2. Product and process as partial assessment evidence

Assessment validity depends on what an observed performance can support under the stated AI conditions, not on whether AI use occurred in the abstract (Weidlich, 2026). Product, process, performance and practice each provide partial proxies for capability (Fawns et al., 2026). A final product may conceal how a consequential decision was reached or how much AI contributed, so surface quality alone can provide weak evidence for attribution (Kofinas et al., 2025; Ebrahimzadeh et al., 2026). The present assignment combines two proxies - a final report and an assessed process record - and treats their value as relational rather than additive.

Process-oriented designs respond by making selected parts of production available for judgement rather than attempting complete visibility (Winstone et al., 2026; Chhetri Thapa & Lewis, 2026). Process windows can expose revision, verification and decision-making, but assessed records can also be selected, reconstructed or shaped for the rubric (Fawns et al., 2026; Mohamed & Temimi, 2026). Process evidence can therefore narrow the information gap between student and assessor without becoming a complete production history or an automatic guarantee of authenticity (Fawns et al., 2026; Tsiligkiris, 2026).

Process visibility and process authentication are different claims (Fawns et al., 2026; Tsiligkiris, 2026). A record does not certify responsibility merely because it exists; its evidential value depends on the decision documented, the capability at stake and the warrant connecting the evidence to the assessment claim (Weidlich, 2026). Matching process to product is therefore used here as an evidential triangulation strategy: a process trace can strengthen, qualify or weaken attribution when its consequence can be located in the final artefact.

### 2.3. Matching interaction traces to final artefacts

Process traces support several different assessment inferences. Interaction-quality approaches use dialogue to assess how actively students steer AI and make domain-specific expertise visible (Oliveira et al., 2025). Prompt-level approaches can classify the cognitive demand expressed in students' questions, treating prompts as externalisations of engagement under a validated measurement design (Chang & Li, 2026). Process-oriented assessment instead uses selected traces to complement final products by making revision, judgement and verification more inspectable (Winstone et al., 2026; Tsiligkiris, 2026). The present study asks a narrower attribution question. The design neither scores learning from interaction quality nor treats prompts as cognition or submitted process evidence as authentication. The analysis matches two partial proxies - the process record and final report - to ask whether a consequential methodological choice expressed during AI-supported work is enacted in the disciplinary artefact ultimately assessed. Convergence can strengthen the warrant for attributing that specific choice; divergence or later report-ready delegation can weaken attribution elsewhere in the same workflow (Fawns et al., 2026; Weidlich, 2026).

Final-artefact matching matters in a compressed research assignment because a 1,000-word report necessarily omits much of the exploration, implementation and discarded alternatives that preceded it. Absence from the final product does not establish absence from the production process, while product quality alone may not establish who exercised the relevant judgement (Fawns et al., 2026; Weidlich, 2026). We therefore identify consequential reasoning visible in the submitted process record and ask whether its substantive consequence appears in the report. That comparison distinguishes conversational activity from enacted methodology without treating prompt fluency or interaction volume as educationally diagnostic on their own (Saqr et al., 2026; Isaza Dominguez et al., 2026).

Evaluative judgement provides one reason to care about that link. Students develop quality judgement through comparison, feedback use and decisions about standards (Sadler, 1989; Boud & Molloy, 2013; Tai et al., 2018; Nicol, 2021). GenAI can supply alternatives, explanations and evaluative information, but the assessment question is whether students judge that material and enact the resulting decision rather than merely receive it (Bearman et al., 2024). Matching an exchange to the final artefact makes that enactment more inspectable.

### 2.4. Methodological responsibility, uptake and delegation

Neighbouring concepts differ by the object being attributed. Epistemic responsibility concerns whether learners retain judgement across knowledge-related activity rather than defer indiscriminately to an external source (Du & Yuan, 2026). Coauthorship integrity concerns whether students remain accountable for AI-assisted work submitted under their name and can defend the reasoning it contains (Ebrahimzadeh et al., 2026). Validity reasoning asks whether an observed performance warrants the intended interpretation about student capability (Weidlich, 2026), while authenticated-process accounts focus on designs that make judgement, verification and responsibility more inspectable (Tsiligkiris, 2026). Methodological responsibility narrows these broader concerns to a consequential research choice linking data to claims. The relevant question is not whether a student was globally 'responsible' for the report, but what evidence supports attributing a particular choice of proxy, preprocessing step, comparator, assumption check or interpretation boundary to that student. Because the unit of interpretation is the decision, attribution can be strong for one part of a workflow and weak for another. A student may, for example, set defensible criteria for preprocessing and later delegate report-ready prose. This decision-specific scope is why process-to-report uptake and delegation risk are analysed separately rather than collapsed into a single judgement of AI use.

Two analytic questions follow. Process-to-report uptake asks whether consequential reasoning visible in a process record appears in the final report through dataset justification, methodological comparison, evidence checking, limitation or cautious interpretation. Delegation risk asks whether report-ready AI production or AI-led reasoning makes a consequential choice or formulation less attributable. Delegation risk is not misconduct: rule compliance and attribution validity are different questions (Weidlich, 2026; Mohamed & Temimi, 2026). Uptake and delegation can therefore coexist within one workflow, which is why they are interpreted separately in the matched analysis.

## 3. Context, data and methods

### 3.1. Assessment context and elicited process evidence

The case study examines an assignment delivered during the 2025/26 academic year on a postgraduate module in Data Science taught in the School of Social Sciences at the University of Manchester. Students had encountered Topological Data Analysis (TDA) and Google Trends examples in lectures and laboratory sessions. The assignment tasked students with applying TDA to a time series of their own choice. The assignment was worth 40% of the module mark, capped the final report at 1,000 words and required students to identify a suitable series, conduct topological analysis, connect TDA with conventional time-series techniques and discuss implications for knowledge.

FHEQ Level 7 criteria formed part of the assignment design; they are used here as a qualification-level reference rather than a claim that one task exhausts master's-level attainment. Relevant expectations include critical awareness, understanding of research techniques, originality in applying knowledge, critical evaluation of methodologies, sound judgement with incomplete data, self-direction and personal responsibility (Quality Assurance Agency for Higher Education [QAA], 2024). Requiring students to justify data, compare methods, evaluate limitations, interpret results and account for AI-supported decisions was intended to elicit evidence relevant to those capabilities.

GenAI was integrated into the task rather than treated as prohibited assistance. Students could use a GenAI tool of their choice to discuss data, alternative methods and code, while a non-GenAI route allowed students to document their methodological reasoning instead. The report contributed 80% of Assignment 2 and the process component 20%; only student prompts were formally assessed in the GenAI component. High-grade descriptors rewarded student leadership, methodological sophistication and critical challenge to AI suggestions, so the retained records are assessment-elicited process evidence rather than unobtrusive logs of spontaneous AI use.

Marking and research analysis used the records differently. Marking focused on student prompts, whereas the audit treated each retained exchange as an interactional case and used AI responses only as context for interpreting what the student subsequently challenged, accepted, refined or delegated. AI responses are not treated as evidence of student capability. Matched report evidence instead indicates whether selected methodological reasoning was enacted in the final disciplinary product.

The brief also created an explicit verification expectation. Students could ask GenAI for literature, but the instructions warned that GenAI could hallucinate references and required students to consult the literature themselves before submission. Visible epistemic auditing can therefore be interpreted against a task condition that explicitly required independent verification.

### 3.2. Evidence base and corpus verification

For analysis, each student's Assignment 2 submission was assigned an anonymised identifier from Case 01 to Case 43. A case denotes one student and links that student's final report, submitted process evidence and relevant assessment record. Case numbers are identifiers only; they do not indicate mark order, interaction type or analytical importance.

Corpus verification identified 43 submitted process records matched to 43 final reports; these 43 cases comprised the complete set of submitted Assignment 2 cases. Forty-one could be aligned as verified GenAI interaction records for the formal interaction-practice audit. The remaining two cases were retained in the broader 43-case evidence base but were not included in that 41-case GenAI audit: Case 30 followed the permitted non-GenAI route, while Case 01 retained a report plus code/output material but no verifiable student-AI dialogue. Interaction-practice counts therefore use 41 as the denominator, while the complete 43-case evidence base remains relevant to the assessment design and process-product comparison.

Process records varied in format: 32 verified cases were high-quality machine-readable records, eight required visual inspection of screenshot or image-based conversations, and one combined text and visual AI artefacts. Multiple artefacts belonging to one student were combined at case level, and two submissions that contained report and interaction material in the same document were separated analytically. Verification concerns the submitted evidence; the study cannot establish whether students used additional tools, omitted exchanges or verified sources elsewhere. That inability to see additional exchanges mattered for marking also, because students could only achieve marks for what they submitted. A strong correspondence between submitted GenAI conversations and the actual use of GenAI by the students is thus expected.

A short anonymous end-of-assignment survey generated four responses. The survey asked about students' experience of the assignment format and GenAI use. The response count is too small for prevalence claims, so survey material is used only as supplementary student voice alongside the assessed evidence.

### 3.3. Model-mediated interaction-practice coding

ChatGPT (OpenAI, GPT-5 family, including GPT-5.6 Sol) served as the coding agent for the case-level audit conducted in October 2026. The coding unit was the student case: the complete retained GenAI process record, including student prompts and AI responses, rather than isolated turns. Multiple AI artefacts belonging to one student were combined at case level. Screenshot-based records were inspected visually by the coding agent rather than treated as missing because machine-readable text was unavailable.

Exploratory reading of the same submitted corpus generated the eight-practice typology before the structured 41-case audit; the categories were not specified a priori from an external theory. Recurrent functions were consolidated around technical/tool use, evaluative engagement and delegation, the observable definitions were then stabilised, and the formal case-level pass applied those definitions across all 41 verified GenAI records. The practices were orientation seeking, dataset brokerage, criteria-led selection, technical scaffolding, critical interrogation, epistemic auditing, interpretive judgement and delegative production. Appendix A reproduces the decision rules recorded in the historical audit codebook and pairs each practice with a case-specific, de-identified example from the retained audit or matching notes.

Each practice received 0 when not evidenced, 1 when present and 2 when prominent or explicit. N/A was reserved for records that were not appropriate to score as GenAI interactions; the 41 verified records were coded 0/1/2 across all eight practices. The matrix is used as structured descriptive mapping of what appeared in the submitted records under this analytical framework. It is not a validated scale, a deterministic classifier, a population prevalence estimate or a claim about stable student attributes.

The historical record does not retain a verbatim model prompt, so the study does not claim exact rerun reproducibility. Reports and marks had already been available in the wider project environment when the formal audit was conducted, and no deliberate blinding procedure was used. The record does not establish that report or mark information was actively consulted for individual interaction codes. The authors subsequently reviewed the substantive interpretations used in the manuscript and accepted them for reporting; that review is not presented as independent recoding.

### 3.4. Within-corpus and matched process-product analysis

RQ1 used two levels of the audit matrix. Presence counts identified cases scored 1 or 2 for each practice, while prominent counts identified score-2 cases. Selected intersections then examined whether critical interrogation, epistemic auditing and interpretive judgement appeared alongside one another or alongside delegative production. These co-occurrence counts are descriptive intersections of case-level codes; they do not imply latent dimensions, sequence or causal relationships.

RQ2 used interpretive matched-case annotations produced during the earlier process-report audit. Process-to-report uptake described how directly consequential methodological reasoning visible in the process record could be related to choices enacted in the final report. Historical labels were not generated from a validated ordinal rubric and included several variants. For manuscript-level summary, labels beginning with Strong or Very strong were grouped as strong/very strong uptake. Four remaining labels - Partial, Partial-to-strong, Moderate and Moderate-to-strong - formed an intermediate/partial group. Strong/very strong annotations were used where a clear decision-specific bridge linked process reasoning to the report, as in Case 37's framing of a Google Trends proxy or Case 42's preprocessing justification. Intermediate/partial annotations described weaker or less direct bridges, as in Case 07, where planning and technical support were visible but the retained interaction explained fewer of the methodological choices enacted in the final analysis. The grouping is descriptive and does not convert the historical annotations into a validated scale.

Delegation risk was a separate matched-case annotation concerning whether report-ready AI production or unexamined AI reasoning made responsibility for a consequential choice or formulation less attributable. The historical audit used none observed, present and clear. None observed means that the retained record did not contain a documented report-ready or decision-substituting episode relevant to the matched interpretation; it does not prove that no delegation occurred outside the record. Present denotes some report-ready production or AI-led reasoning that created attribution ambiguity, whereas clear was reserved for explicit instances such as Case 34, where analytical notes recorded material intended for direct copy-and-paste, or Case 42, where the student requested a report section after substantive methodological discussion. These annotations answer a different question from uptake and are reported as descriptive historical judgements rather than validated dimensions.

Cases 37 and 42 were selected after completion of the case-level audit because they provide contrasting, clearly documented high-uptake configurations. Case 07 was selected as an intermediate/partial-uptake contrast. Marks were not used as a selection criterion. Case 37 records an explicit authorship boundary alongside strong methodological uptake. Case 42 records substantive methodological challenge together with a later request for report-ready prose. Case 07 records substantial orientation and workflow planning but a weaker visible bridge between the process record and the methodological choices enacted in the report. To avoid overstating source exactness, process fragments are reported as close paraphrases of the retained de-identified audit and matching notes rather than as verbatim transcript quotations.

### 3.5. Ethics and governance

The University of Manchester ethics decision-tool was completed for the analysis of assessed assignment materials. The tool determined that formal ethics committee review was not required. A separate ethics decision-tool assessment covered the anonymous survey activity and likewise determined that formal committee review was not required. Participants were adults, and survey respondents consented to research use of their anonymous responses. Manuscript-facing analysis uses anonymised case labels.

## 4. Results

Matched process-product analysis produced the paper's central result: evidence supporting a methodological choice could remain strong even when delegation risk appeared elsewhere in the same workflow. The corpus audit establishes how common different submitted interaction practices were; the matched cases show what those traces contribute when their methodological consequences can be located in the final report. Assessment marks and four survey responses provide context only.

## 4.1. Assessment performance as context

The 43 submitted cases showed variation in both product and process performance. Mean report performance was 69.79 (range 52-84), the process component averaged 67.63 (range 56-81), Assignment 2 overall averaged 69.35 and the final module mark averaged 70.62. Report and process marks were positively but modestly associated (Pearson $r = .34$; Spearman rho = .42). The process component contributed 20% of Assignment 2 and differentiated assessed performance, but these figures neither establish distinct constructs nor support a causal claim about GenAI and attainment.

## 4.2. Interaction practices: ubiquitous implementation, selective evaluation

The descriptive audit separated ubiquitous implementation support from more selective evaluative practices. Technical scaffolding appeared in all 41 verified GenAI records and was prominent in 26. Criteria-led selection appeared in 39 and was prominent in 29; dataset brokerage appeared in 36 and was prominent in 27. Critical interrogation appeared in 20 records, epistemic auditing in 7, interpretive judgement in 25 and delegative production in 15. Table 1 reports the full present/prominent pattern. These counts describe submitted records under the codebook rather than fixed properties of students.

**Table 1. Descriptive model-mediated mapping of interaction practices in 41 submitted GenAI process records**

| Interaction practice | Present (1 or 2) | Prominent / explicit (2) | Observable form |
| --- | --- | --- | --- |
| Orientation seeking | 6/41 | 3/41 | Clarifying the brief, rubric, scope or structure |
| Dataset brokerage | 36/41 | 27/41 | Identifying data sources, domains or candidate topics |
| Criteria-led selection | 39/41 | 29/41 | Applying frequency, access, noise, interpretability or TDA-suitability criteria |
| Technical scaffolding | 41/41 | 26/41 | Requesting code, embeddings, workflow support, plots or debugging |
| Critical interrogation | 20/41 | 11/41 | Requesting weaknesses, artefacts, limitations or alternatives |
| Epistemic auditing | 7/41 | 5/41 | Checking references, claims, provenance or evidential support |
| Interpretive judgement | 25/41 | 14/41 | Asking what results mean and what can or cannot be inferred |
| Delegative production | 15/41 | 4/41 | Requesting or receiving report-ready reasoning or prose |

Notes: Table provides examples of student use of GenAI within the production of a written assignment. Uses are noted as being present, or prominent in the work package. The work package includes both the final assignment and the conversation between the student and GenAI. Only reports with accompanying GenAI conversations are included within the analysis.

Technical scaffolding functioned as a task baseline rather than a discriminator of stronger attribution evidence. Technical scaffolding appeared in all 41 verified records; across the corpus it included code, embeddings, rolling windows, persistence diagrams, parameter explanations and debugging. Criteria-led selection was also widespread: students narrowed options using temporal frequency, sample length, access, noise, substantive relevance and TDA suitability. Attribution-relevant evidence became more informative when implementation or selection turned into a question about why a parameter mattered, whether preprocessing might create an artefact or what TDA added beyond a conventional comparator.

Critical interrogation supplied a different kind of evidence. Submitted exchanges asked for methodological weaknesses, requested realistic appraisals and questioned whether preprocessing could create spurious topological features. Critical interrogation and interpretive judgement co-occurred in 19 of the 20 cases coded for critical interrogation; the count is descriptive and does not imply a tested association.

Epistemic auditing was much less visible. Only 7 of 41 verified process records contained explicit checking of references, claims, hallucinations, provenance or evidential support, despite the brief's requirement to consult the literature because GenAI could hallucinate references. That count does not mean only seven students verified sources; checking may have occurred outside the submitted interaction. It shows that a general verification instruction did not reliably make verification observable in the assessed process record. A lack of evidence in the GenAI process documents may be indicative that source verification was a human task that was not trusted to the GenAI. We cannot conclude on the extent to which non-documented reference checking took place.

## 4.3. Evaluative practices and delegative production can coexist

Attribution-relevant practices could coexist with delegative production. Nine cases contained both critical interrogation and delegative production, 12 contained both interpretive judgement and delegative production, and 3 contained both epistemic auditing and delegative production. Case notes show different configurations: Case 09 combined literature checking with methodological critique and no observed delegation risk; Case 11 combined prominent criteria, auditing and interpretation with delegative production; and Case 34 contained report-writing material intended for direct copy-and-paste. These intersections show that challenge, verification or interpretation did not preclude later report-ready production.

Disciplinary challenge was visible in cases where students questioned the analytical consequences of AI suggestions rather than merely requesting better output. Case 31 asked for the largest methodological weakness in an S&P 500 TDA design, questioned sector reclassification and non-stationarity, and sought fair conventional baselines. Case 41 questioned rolling expected-goals data, interpolation and whether preprocessing could create spurious topological structure. Such exchanges expose criteria about comparability, artefact generation and inferential fairness rather than simply displaying prompt complexity (Weidlich, 2026).

## 4.4. Strong uptake can coexist with delegation risk

Matched process-report analysis showed that strong uptake could coexist with delegation risk. Delegation risk was annotated as none observed in 26 cases, present in 11 and clear in 4. Uptake labels were generally strong: 37 of the 41 verified GenAI cases fell into the strong/very strong group and four into the intermediate/partial group. Among the 15 cases with present or clear delegation risk, 14 showed strong/very strong uptake and one showed intermediate/partial uptake. Among the 26 cases with no observed delegation risk, 23 showed strong/very strong uptake and three showed intermediate/partial uptake. Table 2 displays the full descriptive cross-tabulation.

**Table 2. Descriptive cross-tabulation of historical uptake and delegation-risk annotations**

| Delegation risk | Strong / very strong uptake | Intermediate / partial uptake | Total |
| --- | --- | --- | --- |
| None observed | 23 | 3 | 26 |
| Present | 10 | 1 | 11 |
| Clear | 4 | 0 | 4 |
| Total | 37 | 4 | 41 |

Notes: Summary of observed delegation amongst the 41 assignments for which GenAI conversations were available. Delegation risk occurs where students leave a higher proportion of the verifiable production to GenAI.

The cross-tabulation is not evidence that uptake and delegation are statistically independent. Strong/very strong uptake was already common across the corpus (37/41), and only four cases fell into the intermediate/partial group, so the table has little capacity to establish an association or its absence. Its descriptive contribution is narrower: strong uptake did not preclude observed delegation risk, and absence of observed delegation did not guarantee a strong process-to-report bridge. Uptake and delegation therefore remain distinct analytic questions whose relationship is best interpreted through the matched cases rather than treated as a property established by the cross-tabulation.

Case 07 illustrates the lower-uptake configuration. The process record focused on parsing the assignment and laboratory materials, planning a distinction-level workflow and clarifying assessment criteria. Its audit codes showed orientation seeking, criteria-led selection and technical scaffolding, but no critical interrogation, epistemic auditing or interpretive judgement; delegative production was present. The final report developed a substantive cross-asset co-movement analysis of the S&P 500, KOSPI and USD/KRW using H1 topology and conventional correlation, but the retained interaction provided only a partial visible bridge to those enacted methodological choices. The audit therefore recorded partial uptake and present delegation risk. This contrast matters because a technically productive conversation need not preserve strong evidence of how final disciplinary decisions were reached.

## 4.5. Matched cases provide the primary decision-level evidence

Case 37 illustrates how process-product matching can strengthen evidence relevant to attributing a particular decision. The student rejected suggested topics, proposed a buy-now-pay-later (BNPL) question and explicitly prohibited the AI from writing the report. The final report preserved consequential distinctions developed through the process: Google Trends was framed as online attention rather than realised BNPL use, the analysis used a six-month sliding-window embedding and the resulting structure was interpreted as changing and partly event-driven. Under an attribution-focused validity argument, agreement between the expressed reasoning and the enacted choice supplies complementary evidence for the warrant connecting the submitted work to student judgement (Fawns et al., 2026; Weidlich, 2026). It does not make responsibility directly observable.

Case 42 demonstrates why attribution remains local to decisions within the same workflow. The student challenged whether weekly cycles were noise that could obscure an epidemiological signal and questioned stationarity and embedding choices. The final report selected linear interpolation over cubic splines to avoid artificial curvature and used RobustScaler to limit scale and outlier effects in the multivariate TDA workflow. Later, however, the student asked the AI to write a 200-word report section defending preprocessing choices. The matched evidence therefore strengthens attribution for the methodological choices that were visibly interrogated and enacted while simultaneously weakening attribution for the report-ready formulation generated later (Ebrahimzadeh et al., 2026; Weidlich, 2026).

**Table 3. Matched process-report illustrations of contrasting uptake and delegation configurations**

| Anonymised case | Process evidence | Matched report evidence | Interpretation |
| --- | --- | --- | --- |
| Case 07 | Orientation and workflow planning around the brief, lab files and assessment criteria; technical support and delegative production present; little visible challenge or interpretation. | Report developed S&P 500, KOSPI and USD/KRW co-movement using H1 topology and conventional correlation. | Partial uptake with present delegation risk; the process record provides a weaker decision-specific bridge to the final design. |
| Case 37 | Explicit authorship boundary; student rejected suggested topics and proposed the BNPL question. | Report distinguished online attention from actual BNPL use, specified the embedding and retained cautious event-related interpretation. | Strong uptake with no observed delegation risk; student criteria and production boundary remain visible. |
| Case 42 | Student challenged weekly cycles, stationarity and embedding, then later requested a 200-word report section. | Report justified interpolation and scaling choices that corresponded to the methodological discussion. | Very strong uptake and clear delegation risk coexist within one workflow. |

Notes: Case numbers refer to the combination of an individual students’ assignment and GenAI conversation. The numbers ensure anonymity of the students.

### 4.6. Student feedback as contextual evidence

Only four students completed the anonymous feedback survey, so the responses cannot represent the cohort. All four nevertheless described GenAI as helpful for developing the assignment. Open-text comments located that value across the research process: one respondent described support from shaping the research question through evaluating methodological techniques and writing code, while another reported taking the analysis further because GenAI made otherwise time-consuming methods easier to investigate. These comments provide limited student-reported evidence that GenAI could function as a scaffold for methodological exploration rather than merely a writing aid.

The same four responses also exposed tensions in the design. Respondents mentioned hallucinated references, uncertainty about how much to ask AI when the conversation itself was assessed, and the need for human judgement when interpretation in novel areas became unreliable. One response characterised such interpretation as 'hit or miss'. These comments are illustrative only, but they echo patterns in the assessed corpus: technical extension and methodological support appeared alongside verification demands, uncertainty and the need to retain responsibility for interpretation.

## 5. Discussion

### 5.1. Matching changes the evidence available for attribution

Matched process-product evidence supplies the primary empirical contribution. Products and processes are different assessment proxies, each partial in what it makes visible (Fawns et al., 2026). A final report shows which proxy, preprocessing choice, comparison and interpretation were ultimately submitted; a process record preserves selected evidence about how those choices were framed, tested or delegated. Reading them together changes what an assessor can attribute because product quality alone does not establish who exercised the judgement and process visibility alone does not authenticate it (Ebrahimzadeh et al., 2026; Weidlich, 2026; Tsiligkiris, 2026).

Matching changes the warrant, not the ontological status of the evidence. When a student states a criterion in the process record and the final report enacts the same methodological choice, the two artefacts provide convergent evidence about that decision. Convergence does not prove that the student originated the criterion, reveal the student's internal cognition or establish that the interaction caused the final choice. It does, however, give the assessor more to work with than either artefact supplies alone: the report identifies the decision that was submitted, while the process record shows how that decision was framed, questioned or justified under the assessment conditions (Fawns et al., 2026; Weidlich, 2026). Case 42 makes the boundary concrete. The process record questions weekly cycles, interpolation and embedding choices; the final report then uses linear interpolation and RobustScaler with methodological justification. That consistency adds evidence relevant to attributing those choices. Later, the same student asks the AI for report-ready prose defending preprocessing. The matched record therefore strengthens attribution for the visibly interrogated methodological decisions while weakening attribution for the later formulation work. Process-product matching is useful precisely because it can localise those differences instead of classifying the entire submission as either student-owned or AI-delegated (Ebrahimzadeh et al., 2026).

Process-oriented models make judgement, verification and revision more inspectable while recognising that visibility is not the same as validity or authentication (Winstone et al., 2026; Tsiligkiris, 2026). The wider corpus shows that the coexistence illustrated by Case 42 was not exceptional: 14 of 15 cases with present or clear delegation risk also had strong/very strong uptake. Because strong uptake dominated the corpus, this cross-tabulation cannot establish independence or a population relationship. It supports the narrower conclusion that strong uptake did not preclude delegation risk. Oliveira et al. (2025) distinguish collaborative engagement from passive delegation at the interaction-profile level; the present matched analysis shows why those features need not describe mutually exclusive students or workflows.

Case 07 marks the complementary boundary. Its record supported orientation, planning and technical work but preserved only a partial visible bridge to the methodological choices enacted in the report. Avoiding clear delegation was therefore not sufficient for strong attribution, just as strong uptake was not sufficient to eliminate delegation risk. Interaction-quality frameworks already link process data to written outcomes (Oliveira et al., 2025; Isaza Dominguez et al., 2026); the contribution here is to ask what that link means for one consequential disciplinary decision.

## 5.2. Corpus mapping describes practice, not responsibility

Corpus mapping provides a secondary contribution by separating ubiquitous technical support from more selective evaluative practice. Technical scaffolding appeared in every verified interaction, whereas critical interrogation appeared in 20, epistemic auditing in 7 and interpretive judgement in 25. Present/prominent counts are descriptive rather than a hierarchy of student quality. Their value is to show why interaction volume or technical fluency cannot stand in for disciplinary judgement, a conclusion consistent with evidence that prompt frequency and long threads do not necessarily track richer engagement (Saqr et al., 2026; Isaza Dominguez et al., 2026).

The audit's inferential status also differs from stronger interaction-measurement designs. Chang and Li (2026) use a fixed prompt, model and human validation to classify prompt-level cognitive demand, whereas the historical audit here lacks exact model/prompt provenance and analyses records produced for assessment. Students also knew that strong process marks rewarded leadership and challenge. We therefore use the 41-case coding only to map submitted practices, not to measure cognition or stable student capability (Mohamed & Temimi, 2026).

Those constraints clarify rather than remove the design value of process evidence. Selected process windows can be aligned with learning outcomes and expose revision, verification and decision-making without requiring exhaustive transcripts (Winstone et al., 2026). In the present corpus, implementation support dominated many records while attribution-relevant decisions appeared selectively. Assessment outcomes and four student comments provide useful context - including variation in process marks, reported support for coding and methodological exploration, and concerns about hallucinations - but the matched process-product cases remain the primary evidence for methodological attribution.

### 5.3. Methodological responsibility as decision-specific attribution

Methodological responsibility is useful here only as a bounded attribution lens. Du and Yuan (2026) locate epistemic dependence in learner uptake and judgement displacement; Ebrahimzadeh et al. (2026) ask whether students remain accountable for AI-assisted work; Weidlich (2026) asks what capability can defensibly be attributed to observed performance; and Tsiligkiris (2026) emphasises visible judgement and verification. Our narrower object is the chain connecting data to claims: who accepted a proxy, chose or rejected preprocessing, selected a comparator, checked an assumption or bounded an inference. Attribution challenges have also been documented at the wider institutional level where the degree certificate is the evidence for institutional claims of graduate learning (Meng et al., 2026). Aggregated over the learning experience, our narrower object then speaks to those wider attributional challenges for the university sector.

Decision-specific attribution prevents those observations from becoming global labels for students. Hybrid AI practices can strengthen judgement in one part of a project and weaken epistemic control in another (Bareither & Griessl, 2026). The present co-occurrences make that point assessment-relevant: one student can challenge preprocessing and later delegate report-ready production, while another can avoid obvious delegation but leave little evidence that exploratory reasoning shaped the final analysis. Prompts therefore inform attribution without establishing an internal cognitive state; the consequential decision, not the person or amount of AI use, remains the unit of interpretation (Chang & Li, 2026).

### 5.4. Designing process evidence around consequential decisions

Assessment evidence should be designed backwards from the inference to be supported rather than forwards from the technology being used (Weidlich, 2026). Designers can first identify the decisions that matter - for example, why a student accepted a Google Trends proxy, rejected a smoother interpolation, chose a comparator or bounded an interpretation - and then choose a small number of process windows that expose the reasoning needed to assess those choices (Winstone et al., 2026). Because FHEQ Level 7 criteria formed part of the assignment design, they provide a relevant reference through expectations around critical awareness, research techniques, methodological evaluation, judgement, self-direction and responsibility (QAA, 2024). A process window is useful when it makes evidence about one of those capabilities more inspectable, not because it records AI use as such.

Selective process evidence also fits the 4Ps account of assessment proxies: product, process, performance and practice supply different evidence and should be chosen for the inference at stake rather than collapsed mechanically (Fawns et al., 2026). In AI-supported research, a final report can show the analysis ultimately submitted, while a short process extract can show why a dataset, preprocessing choice or interpretation was accepted. The aim is complementarity, not replacement of product assessment.

For this assignment, a leaner process design would not require submission of a complete chatbot transcript. Three short decision windows would cover much of the attributional problem exposed by the corpus: first, a dataset or proxy choice accompanied by the student's acceptance criteria; second, one consequential methodological alternative or preprocessing choice with reasons for accepting and rejecting options; and third, one verification or interpretation decision recording what was checked and what changed. Students using a non-GenAI route could provide equivalent evidence through concise decision notes, annotated drafts or another trace of the same reasoning. Such a design would align the evidence collected with the master's-level capabilities the task seeks to elicit, while avoiding rewards for conversation length or prompt fluency (QAA, 2024; Winstone et al., 2026). It would also keep verification visible without implying that one documented check exhausts the student's wider source evaluation (Tsiligkiris, 2026). Meng et al., (2026) provide the institutional level perspective, emphasizing the need to reconnect AI-supported performance with attributable human competence.

The corpus provides direct justification for two of these windows. Criteria-led selection appeared in 39 records, showing that students often articulated standards for datasets, methods or interpretations; a brief criteria window would preserve the basis on which one consequential option was accepted or rejected (Nicol, 2021). Epistemic auditing appeared in only seven records despite explicit verification instructions, so a dedicated verification window would make at least one act of source or claim checking inspectable without implying that it captures all verification (Tsiligkiris, 2026; Winstone et al., 2026). These findings support selective evidence around decisions that matter rather than a second layer of documentation.

Co-occurrence results caution against awarding a global 'critical AI user' label from one sophisticated exchange. Twelve cases combined interpretive judgement with delegative production, and nine combined critical interrogation with delegative production. Assessors should therefore relate process evidence to the particular capability and final artefact under review (Weidlich, 2026). Case 30 also shows that the principle is technology-neutral: a documented rationale can expose criteria and decisions without a chatbot transcript. Process visibility should therefore be designed around consequential reasoning rather than AI surveillance.

A lean design is also more defensible in practice. Process-oriented assessment can create equity, communication and staff-workload burdens (Chhetri Thapa & Lewis, 2026). Sampling a small number of decision-relevant traces, allowing equivalent non-GenAI evidence and avoiding rewards for transcript volume limits those costs while keeping the assessment focused on disciplinary judgement.

### 5.5. Limitations

Several limitations bound interpretation. Evidence comes from one postgraduate module and one short research assignment, so counts cannot be generalised to higher education or other disciplines. Students knew that process evidence was assessed and could omit interactions, work across other tools or verify sources elsewhere. The retained records are therefore partial, assessment-elicited performances rather than complete production histories (Fawns et al., 2026).

Matched evidence remains non-causal. Process and report records can show that visible reasoning coincided with a final methodological choice, but not that the interaction caused the choice, improved learning or increased assessment validity. Uptake and delegation-risk labels are historical interpretive annotations rather than validated ordinal measures, so worked cases carry the decision-specific interpretation. A direct next test would compare assessor judgements under product-only and matched process-product conditions, using multiple raters to examine whether added process evidence changes attribution, scoring agreement or confidence without assuming that such changes are improvements.

## 6. Conclusion

This paper asked what evidence from the research process adds to the assessment of methodological responsibility when GenAI supports postgraduate research. The case study followed the complete set of submitted Assignment 2 cases from a postgraduate Data Science module in the School of Social Sciences at the University of Manchester, linking assessed records of the route to the final report with the disciplinary artefact that students submitted. Corpus mapping showed that technical scaffolding was ubiquitous but did not by itself distinguish responsibility for consequential choices. More importantly, the matched cases showed that methodological reasoning could be carried into the final report while report-ready production was delegated elsewhere in the same workflow; absence of visible delegation likewise did not guarantee a strong process-to-product bridge.

The value of the analysis lies in shifting attention from whether students used AI to how particular research decisions can be attributed. Matching selected evidence from the research process to the final artefact can strengthen or qualify the evidence available for who chose a proxy, accepted a preprocessing step, selected a comparator, verified a claim or bounded an interpretation, while neither source reveals cognition or proves origin on its own. For assessment design, the implication is to elicit compact evidence around these consequential decisions - criteria, alternatives, verification and interpretation - rather than reward transcript volume. The Manchester case study does not establish a universal model for AI-supported assessment, but it shows how decision-focused process evidence can preserve the visibility of methodological judgement when GenAI is integrated into disciplinary research-led teaching.

## Acknowledgements:

The authors thank participants at The University of Manchester School of Social Sciences Teaching Showcase 2026 for comments on an earlier version of the paper.

## Data availability:

Raw assessed coursework and student-AI interaction records are not publicly available because they contain student work and potentially identifying information. The manuscript reports anonymised case-level summaries; any further access would be subject to institutional governance and applicable data-protection requirements.

## Funding:

This research received no external funding.

## Declaration of competing interest:

The authors declare no competing interests.

# Appendix

## Appendix A. Interaction-practice codebook and illustrative submitted evidence

The historical audit recorded generic 0/1/2 decision rules in its codebook. Table A1 reproduces those recorded rules and pairs each practice with one case-specific, de-identified example drawn from the audit or process-report matching notes. Examples are reported as close paraphrases, avoiding claims of verbatim transcript quotation.

**Table A1. Historical interaction-practice codebook and case-specific illustrative evidence**

| Practice | Operational definition | Recorded historical 0/1/2 decision rule | Case-specific illustrative evidence |
| --- | --- | --- | --- |
| Orientation seeking | Clarifies the brief, rubric, task scope or expected workflow before substantive analysis. | 0 = Not evidenced. 1 = Present but limited. 2 = Explicit/prominent. | Case 07 used the assignment brief, laboratory files and grade criteria to plan a distinction-level workflow before substantive analysis (close paraphrase of matching notes). |
| Dataset brokerage | Uses AI to identify, source or compare candidate datasets, series or topical domains. | 0 = Not evidenced. 1 = Present. 2 = Repeated or central. | Case 38 asked for UK mobility datasets ranked by TDA value, temporal frequency, nonlinearity or regime-shift potential and social relevance (close paraphrase of matching notes). |
| Criteria-led selection | Applies explicit disciplinary or practical criteria to choose among datasets, methods, parameters or interpretations. | 0 = Not evidenced. 1 = Present. 2 = Explicit/prominent. | Case 16 narrowed candidate societal-behaviour datasets using frequency, access and TDA-suitability constraints before selecting a mobility series (close paraphrase of matching notes). |
| Technical scaffolding | Uses AI for implementation support such as code, debugging, embeddings, rolling windows, plots or parameter explanation. | 0 = Not evidenced. 1 = Present. 2 = Repeated or central. | Case 42 used the exchange to work through weekly-noise, embedding-dimension and multivariate preprocessing choices in the COVID cases-admissions-deaths analysis (close paraphrase of matching notes). |
| Critical interrogation | Challenges an AI suggestion, assumption, artefact or methodological choice and/or requests weaknesses or alternatives. | 0 = Not evidenced. 1 = Present. 2 = Explicit/repeated challenge. | Case 31 asked for the largest methodological weakness in its S&P 500 design and questioned reclassification, non-stationarity and fair conventional baselines (close paraphrase of analytical notes). |
| Epistemic auditing | Checks references, factual claims, provenance, hallucination risk or evidential support. | 0 = Not evidenced. 1 = Present. 2 = Explicit/repeated checking. | Case 09 asked whether literature-review findings were sound and probed references around persistence norms, market stress and TDA-finance evidence (close paraphrase of matching notes). |
| Interpretive judgement | Evaluates what results mean, what can be inferred and where interpretation should be bounded. | 0 = Not evidenced. 1 = Present. 2 = Explicit/repeated. | Case 41 questioned whether apparent topology in rolling expected-goals data represented a substantive tactical pattern or a preprocessing/interpolation artefact (close paraphrase of matching notes). |
| Delegative production | Requests or accepts report-ready reasoning, prose or other production that may substitute for student formulation. | 0 = Not evidenced. 1 = Present. 2 = Clear/direct. | Case 42 moved from substantive methodological challenge to a request for a 200-word report section; the matched audit therefore recorded clear delegation risk alongside very strong uptake (close paraphrase of audit notes). |

Notes: Practices are the behaviours in the individual student conversations with GenAI and reports. Case numbers refer to the anonymised combinations of student report and GenAI conversation.